\documentclass[aps,prl,reprint,superscriptaddress,longbibliography,amsmath,amssymb]{revtex4-2}
\usepackage{graphicx}
\usepackage{bm}
\usepackage[colorlinks=true,linkcolor=blue!50!black,citecolor=blue!50!black,urlcolor=blue!50!black]{hyperref}
\usepackage{xcolor}
\newcommand{\Za}{Z\alpha}
\newcommand{\eps}{\epsilon}
\newcommand{\ord}{\mathcal{O}}
\newcommand{\me}[1]{\langle #1\rangle}

\begin{document}

\title{Complete Two-Loop Binding Correction $B_{60}$ to the Lamb Shift in Hydrogen}
 \author{Andrzej Czarnecki}
\affiliation{Department of Physics, University of Alberta, Edmonton, Alberta T6G 2E1, Canada}
 \author{Mariusz Puchalski}
 \affiliation{Faculty of Chemistry, Adam Mickiewicz University,
 Uniwersytetu Pozna\'nskiego 8, 61-614 Pozna\'n, Poland}

\begin{abstract}
We determine the previously unknown hard contribution to the two-loop
self-energy in hydrogen and complete the Lamb-shift coefficient
$B_{60}$ of order $\alpha^2(Z\alpha)^6m$: $B_{60}(1S)=-116.77(10)$. Its
self-energy part, $-105.38(10)$, is consistent with extrapolations of
all-order calculations and lies $4.8\sigma$ below
the perturbative estimate used in CODATA 2022, resolving the conflict
between them. We also correct the
coefficient $B_{61}$. Replacing the two-loop self-energy remainder of
CODATA 2022 by ours lowers the predicted $1S$ Lamb shift by
$3.08$~kHz, close to its experimental uncertainty.
\end{abstract}

\maketitle

\emph{Introduction}---Hydrogen has been the touchstone of quantum
electrodynamics (QED) since the discovery of the Lamb shift in
1947~\cite{Lamb:1947zz,Eides:2000xc}. Today the Standard Model
predicts its energy levels to as many as 13 significant
digits. Hydrogen spectroscopy yields the Rydberg constant and the
proton charge radius
$r_p$~\cite{Mohr:2024kco,Maisenbacher:2026nau}. Since 2010,
spectroscopy of muonic hydrogen~\cite{Pohl:2010zza,Antognini:2013txn}
has given an $r_p$ smaller by more than $5\sigma$ than the previously
accepted value~\cite{Maisenbacher:2026nau}.  Because the nuclear-size
correction scales as $1/n^3$, like the leading QED corrections, such a
discrepancy could mean a missing or incomplete QED
term~\cite{Maisenbacher:2026nau}. This proton-radius puzzle led to a
decade of new measurements in
hydrogen~\cite{Beyer:2017gug,Fleurbaey:2018fih,Bezginov:2019mdi,Grinin:2020txk,
  Brandt:2021yor,Bullis:2026ebw}.

The most precise hydrogen value of $r_p$ comes from the 2S--6P transition frequency~\cite{Maisenbacher:2026nau}. It agrees with the muonic value. The measurement tests the Standard Model to $0.7$ parts in
$10^{12}$. In this test the largest contribution to the  uncertainty of the QED prediction,
$126$~Hz of $179$~Hz, comes from the non-logarithmic coefficient $B_{60}$ of the two-photon
(two-loop) corrections~\cite{Maisenbacher:2026nau,Mohr:2024kco}. Replacing the two-loop self-energy of
CODATA 2022~\cite{Mohr:2024kco} by a recent all-order calculation~\cite{Yerokhin:2024cyw} would shift the
predicted $1S$ Lamb shift by about its experimental uncertainty~\cite{Maisenbacher:2026nau}.

\begin{figure}[t]
\includegraphics[width=\columnwidth]{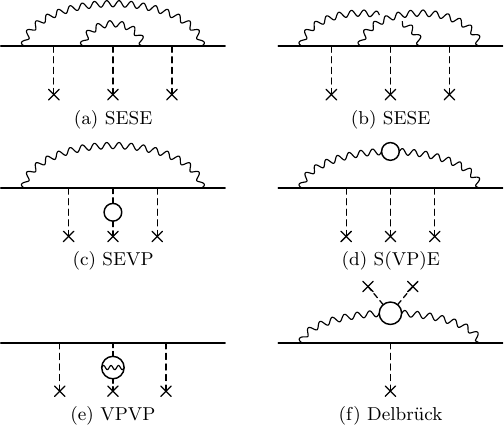}
\caption{Representative diagrams of the sets of Eq.~\eqref{eq:sets}: (a), (b) nested and overlapping SESE,
two of the $82$ diagrams of the hard part; (c) SEVP; (d) S(VP)E; (e) VPVP, the
K\"all\'en--Sabry potential; (f) LbL, virtual Delbr\"uck scattering, in which the radiative photon scatters off two Coulomb photons through a four-point loop. The electron scatters off three Coulomb photons (dashed
lines ending in crosses).}
\label{fig:diagrams}
\end{figure}

Two-loop effects have surprised before~\cite{Yerokhin:2024cyw}: the term of order
$\alpha^2(\Za)^5$~\cite{Pachucki:1994ega,Eides:1995ey,Dowling:2009md} removed a discrepancy between theory and experiment. The logarithmic terms of order $\alpha^2(\Za)^6$~\cite{Pachucki:2001zz} shifted the theory again. In the
 two-loop energy shift of an $nS$ level~\cite{Pachucki:2001zz,Mohr:2024kco}, with $L=\ln(\Za)^{-2}$,
\begin{align}
\Delta E={}&\Big(\frac{\alpha}{\pi}\Big)^{2}\frac{(\Za)^4}{n^3}\,m\Big[B_{40}+\Za\,B_{50}\nonumber\\
&+(\Za)^2\big(B_{63}L^3+B_{62}L^2+B_{61}L+B_{60}\big)+\dots\Big],
\label{eq:B}
\end{align}
 each coefficient is a sum over gauge-invariant sets,
\begin{equation}
B_{ij}=B_{ij}^{\rm SESE}+B_{ij}^{\rm SEVP}+B_{ij}^{\rm S(VP)E}+B_{ij}^{\rm VPVP}+B_{ij}^{\rm LbL}.
\label{eq:sets}
\end{equation}
The sets, shown in Fig.~\ref{fig:diagrams}, are the two-loop self-energy [SESE, Fig.~\ref{fig:diagrams}(a), (b)], the
self-energy with a vacuum-polarization (VP) loop in a Coulomb photon [SEVP, Fig.~\ref{fig:diagrams}(c)] or
in the radiative photon [S(VP)E, Fig.~\ref{fig:diagrams}(d)], the iterated VP and the K\"all\'en--Sabry
potential [VPVP, Fig.~\ref{fig:diagrams}(e)], and light-by-light scattering, including virtual Delbr\"uck
scattering [LbL, Fig.~\ref{fig:diagrams}(f)]. A coefficient without a superscript is the sum. Every
coefficient up to $B_{61}$ has been
computed~\cite{Eides:2000xc,Pachucki:1994ega,Eides:1995ey,karshenboim:1993aa,Pachucki:2001zz,Jentschura:2005xu,Czarnecki:2016lzl}.

For $B_{60}$, Pachucki and Jentschura~\cite{Pachucki:2003gt} computed the two-loop Bethe logarithm $b_L$ and the term $b_M$ of the region where one photon momentum is of order $m$~\cite{Pachucki:2001zz}. They estimated the rest, from the regions where both photon momenta are of order $m$ and from closed fermion
loops, at $15\%$: $B_{60}(1S)=-61.6(9.2)$. CODATA 2022 uses this
value for the SESE set~\cite{Mohr:2024kco,Yerokhin:2018gna}. All-order calculations of the SESE
set~\cite{Yerokhin:2009,Yerokhin:2024cyw,Yerokhin:2025kol} determine, at each $Z$, the remainder
\begin{equation}
G(Z)=B_{60}^{\rm SESE}+\Za\big(B_{72}L^2+B_{71}L+B_{70}\big)+\dots,
\label{eq:G}
\end{equation}
where all coefficients are those of the SESE set. $G(Z)$ replaces $B_{60}^{\rm SESE}$ and the higher-order SESE terms
in Eq.~\eqref{eq:B}. Extrapolated to
$Z=0$, the all-order results gave instead $B_{60}^{\rm SESE}=-90(12)$~\cite{Karshenboim:2019iuq,Karshenboim:2022pod} and,
with data at lower $Z$, $-101.1(5.5)$~\cite{Yerokhin:2024cyw}.

The perturbative and the all-order results are
thus in conflict, at $3.7\sigma$~\cite{Yerokhin:2024cyw}. Since the $2S$--$1S$ difference and the $2P$ states agreed with the $\Za$ expansion,
Ref.~\cite{Yerokhin:2025kol} suggested that the perturbative value misses a state-independent
contribution, proportional to $\me{\delta^3(r)}$.

Here we evaluate $B_{60}$ completely. The new part is the hard contribution: the two-loop forward scattering amplitude of an electron off three Coulomb photons, integrated over their momenta in
dimensional regularization. With the soft regions evaluated in the same scheme, all infrared poles
cancel, and we obtain $B_{60}(1S)=-116.77(10)$ (Table~\ref{tab:budget}), with an uncertainty
$91$ times smaller than CODATA's. The hard part is a contact term, so it contributes
equally to $B_{60}$ of all $nS$ states; it accounts for $41\%$ of $B_{60}^{\rm SESE}$. It is the
contribution conjectured in Ref.~\cite{Yerokhin:2025kol}, and it resolves the conflict in favor of the
all-order calculations. We also correct the value used since 2001 for the logarithmic coefficient
$B_{61}^{\rm SEVP}$. For hydrogen, our value changes the predicted $1S$ Lamb shift by nearly its
experimental uncertainty and the proton radius from hydrogen spectroscopy by $3$ times the
uncertainty of the muonic value.

\begin{table}[t]
\caption{Contributions to $B_{60}(1S)$ from the sets of Eq.~\eqref{eq:sets}. The errors of the hard part
and of the light-by-light term are model estimates of the numerical errors of their lattice
integrals~\cite{SM}; the others are one standard deviation. The soft part contains
our $b_L(1S)$ and $N(1S)$ of Ref.~\cite{Jentschura:2005xu}. Free loops: no further interaction of the loop
fermions with the nucleus.}
\label{tab:budget}
\begin{tabular}{@{}l@{\hspace{4pt}}r@{\hspace{4pt}}l@{}}
\hline\hline
Contribution & \multicolumn{1}{c}{$B_{60}(1S)$} & Source\\
\hline
Soft, $E_L+E_M+E_F$ & $-61.9066(3)$ & this work\\
Hard, $E_H$ & $-43.47(10)$ & this work\\
\quad two-loop self-energy (SESE) & $-105.38(10)$ & \\
Free loops: SEVP & $-6.3166(1)$ & this work\\
\phantom{Free loops:} S(VP)E & $0.283132(50)$ & this work\\
\phantom{Free loops:} VPVP & $-2.8340$ & this work\\
Light-by-light, Delbr\"uck & $-2.713(32)$ & this work\\
Coulomb corr.\ to K\"all\'en--Sabry & $+0.195$ & Ref.~\cite{Krachkov:2023oqc}\\
\hline
Total & $-116.77(10)$ & \\
\hline
\multicolumn{3}{@{}l@{}}{Errors: hard $0.097$, loops $0.032$, $b_L$ $0.0003$}\\
\hline\hline
\end{tabular}
\end{table}

\emph{Method}---We use nonrelativistic QED~\cite{Caswell:1985ui} in $d=3-2\eps$ dimensions, in the scheme
of Ref.~\cite{Jentschura:2005xu} (details in the Supplemental Material~\cite{SM}). The two-loop energy splits
into four regions~\cite{Jentschura:2005xu}: $E_L$ (photon energies of order $(\Za)^2m$), $E_M$
(one photon of order $m$), $E_F$ and $E_H$ (both photons of order $m$, with the electron momentum soft or
hard). Each part has poles up to $\eps^{-3}$ and scales as $(\Za)^{-2n\eps}$, with $n=6,4,2,0$, respectively. The
cancellation of the poles produces the logarithms $B_{63}$, $B_{62}$, $B_{61}$; the finite remainder is
$B_{60}$.

The soft side $S=E_L+E_M+E_F$ follows from Ref.~\cite{Jentschura:2005xu}. We evaluate it in $d$ dimensions,
through the order $\eps^0$ at formal $\Za=1$, including the hard two-loop constants (form factors,
two-Coulomb amplitude) to the orders in $\eps$ that multiply poles; the two-loop vertex agrees with
Ref.~\cite{Ablinger:2017hst}. We also recomputed the two-loop Bethe logarithm $b_L$; the only external
input is the Dirac-delta Bethe logarithm $N(nS)$~\cite{Jentschura:2005xu}.

The hard part is a contact term,
\begin{gather}
E_H=\Big(\frac{\alpha}{\pi}\Big)^2(\Za)^2\,C_H\,\me{\pi\Za\,\delta^d(\bm r)},\quad
C_H=-\frac{8RJ}{\pi^2},\nonumber\\
J=\int_0^\infty\!dk_1\,dk_2\int_{-1}^1\!dc\,
\frac{(k_1k_2)^{-2\eps}\,a_3(k_1,k_2,c)}{(1-c^2)^{\eps}\,q^2},
\label{eq:EH}
\end{gather}
where $R(\eps)=(2\pi)^{2\eps}/\Gamma(2-2\eps)$ is a ratio of angular factors~\cite{SM} and $a_3$ is the two-loop forward amplitude
of an electron at rest scattering off three static Coulomb potentials with momentum transfers $\bm K_1$,
$\bm K_2-\bm K_1$, $-\bm K_2$, with $k_i=|\bm K_i|$, $c=\hat{\bm K}_1\!\cdot\hat{\bm K}_2$ and
$q^2=(\bm K_2-\bm K_1)^2$. There are $82$ irreducible diagrams ($45$ up to mirror
symmetry) without closed fermion loops; Figs.~\ref{fig:diagrams}(a) and \ref{fig:diagrams}(b) show two examples.

Multiloop integrals such as $J$ are usually reduced by integration by parts (IBP) to master integrals, which are then computed, typically from
differential equations, precisely enough to survive the often severe numerical cancellations. This is the
approach we took initially. Over several months we used more than a century of CPU time on several
clusters in Canada and Poland. Some families of integrals needed
a terabyte of memory for weeks. Nodes with that much memory are few and have many cores, whereas our
programs needed a large memory per core. Administrators repeatedly, and understandably, asked us not
to leave most of their cores idle.

With no end in sight, we changed our approach: we gave up the
reduction of $J$ and instead integrated whole diagrams directly (IBP
remains only for the simple on-shell integrals of the small-momentum
expansion).  We combined three techniques, to our knowledge for the
first time: Volkov's subtraction of divergences~\cite{Volkov:2017xaq},
the rapid deterministic Sinc integration~\cite{Stenger:1993}, and
analytic expansions in the extreme regions of the Coulomb momenta.
Sinc integration was applied to Feynman diagrams in
Refs.~\cite{Easther:1999qb,Easther:1999bs,Petrov:2000am}. Easther
recently combined it with Volkov's subtraction for multiloop $g-2$
diagrams~\cite{Easther:2026uqe}. Computers with ordinary memory then
sufficed. The calculation used another century of CPU time and some
GPU time, but it took only a few days, mainly on the Helios, Lem and
Eagle clusters in Poland.

In polar variables $\kappa=(k_1^2+k_2^2)^{1/2}$, $\tan\theta=k_2/k_1$, the integrand has three
singular regions: $\kappa\to0$, where all poles arise; the edges $k_1\to0$ or $k_2\to0$, where $a_3$
factorizes into the two-Coulomb amplitude of $B_{50}$ times $k_i^{-2}$; and $\kappa\to\infty$, where
it falls like $\kappa^{-3}$ up to logarithms. We split
\begin{equation}
J=J_{\rm sub}(\kappa_0;\eps)+J_2+J_4+J_6+J_>(\kappa_0),\qquad \kappa_0=0.2.
\label{eq:split}
\end{equation}
Below $\kappa_0$ the amplitude is expanded in $\kappa$ by regions: each photon is hard ($k\sim m$) or
ultrasoft ($k\sim\kappa^2$), giving four classes that scale as $\kappa^{p}$, $\kappa^{p-4\eps}$ (twice)
and $\kappa^{p-8\eps}$. The hard loops reduce by IBP to on-shell two-loop integrals~\cite{Broadhurst:1991fi},
evaluated in SHELL3 with FORM~\cite{Davies:2026cci}, exactly in $d$ dimensions through $\kappa^6$.
The $\kappa^{-2}$ and $\kappa^0$ terms, integrated over $\kappa<\kappa_0$ and over angles in $d$
dimensions, give $J_{\rm sub}$, which carries all the poles; the $\kappa^2,\kappa^4,\kappa^6$ terms give
$J_{2,4,6}$, which are finite.

\begin{figure}[t]
\includegraphics[width=\columnwidth]{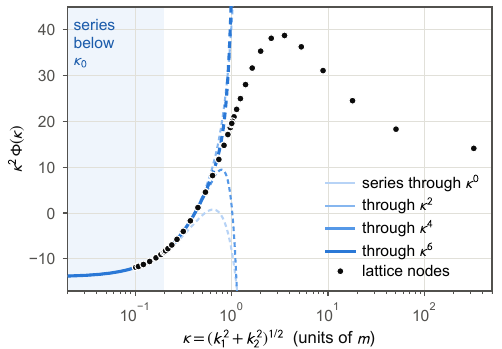}
\caption{The hard integrand $\Phi(\kappa)$ (Eq.~\eqref{eq:EH} integrated over $\theta$ and $c$ at
$\eps=0$, the edge terms removed; $J_>=\int_{\kappa_0}^\infty d\kappa\,\Phi/\kappa$), times $\kappa^2$.
Lines: the small-$\kappa$ series through $\kappa^0,\dots,\kappa^6$, solid where the next order is
negligible. Dots: the lattice. The series is used below $\kappa=0.33$ and the lattice above. Below
$\kappa_0=0.2$ (shaded) the series gives $J_{\rm sub}$ and $J_{2,4,6}$ of
Eq.~\eqref{eq:split}; between $\kappa_0$ and $0.33$ it replaces the lattice in $J_>$.}
\label{fig:phi}
\end{figure}

Above $\kappa_0$, $J_>$ is finite and is computed in four dimensions on a lattice. At each point
$(\kappa,\theta,c)$, every diagram is written in Feynman parameters. The subtraction operators perform the
on-shell renormalization and remove the ultraviolet and infrared divergences diagram by diagram; the integrals over the Feynman parameters, in logarithmic variables, are done as Sinc sums. The edge singularities are subtracted point by point
with the two-Coulomb amplitude and added back analytically as Hadamard finite parts, which equal their
dimensionally regularized values. The $\kappa$, $\theta$, $c$ integrals use nested
Gauss--Kronrod--Patterson rules~\cite{Patterson:1968}, so that each refinement reuses all earlier points
and the difference between levels estimates the error. Between $\kappa_0$ and $0.33$ the series
replaces the lattice (Fig.~\ref{fig:phi}). The error of $J_>$ comes mainly from the Sinc sums. We estimate it from a model of their convergence, which we tested by refining the Sinc step (Table~\ref{tab:checks}).

\emph{Checks}---Table~\ref{tab:checks} collects the tests. (i) The
poles of $C_H$ cancel those of the soft side, and the logarithms agree
with
Refs.~\cite{karshenboim:1993aa,Pachucki:2001zz,Jentschura:2005xu,Yerokhin:2018gna};
our $b_L$ agrees with that of Ref.~\cite{Pachucki:2003gt} and is more
precise. (ii) The same method at one loop reproduces the high-energy
part of $A_{60}(1S)$~\cite{Pachucki:1993hi,Jentschura:2005xu}. (iii)
$C_H$ is independent of $\kappa_0$ within errors, and the lattice and
the series agree where both are computed. (iv) The $\kappa^0$
coefficients of the series, integrated over $\kappa<\kappa_0$, are
multiplied by $1/\eps$.  Their order-$\eps$ terms thus contribute to
$B_{60}$ but not to the poles, and the pole cancellation does not test
them. They were computed a second time, independently: with other
diagram programs, another IBP reduction for the crossed
diagrams~\cite{Klappert:2020nbg,Lange:2025fba}, and another angular
quadrature. The two computations agree. Through $\kappa^0$, each class
of the expansion does not depend, to first order, on the gauge
parameter of either photon, in $d$ dimensions~\cite{SM}. (v) On
lattice rows that carry a large part of the Sinc error, we recomputed
the diagrams that dominate the error with the Sinc step refined by one
level; at each tested point their sum changed by less than its error
estimate. (vi) The hard part cancels in the $2S$--$1S$ difference of
$B_{60}^{\rm SESE}$, which thus tests the soft side; it agrees with
Ref.~\cite{Jentschura:2005xu} and with our fit~\cite{SM} of the
all-order $1S$ and $2S$ results of Ref.~\cite{Yerokhin:2025kol}.

\begin{table}[t]
\caption{Checks (i)--(vi) described in the text. (i) ``same'': as in
Refs.~\cite{karshenboim:1993aa,Pachucki:2001zz,Jentschura:2005xu,Yerokhin:2018gna}. (iii) $C_H$ at
$\kappa_0=0.2$ minus $C_H$ at $0.1$, i.e., $8/\pi^2$ times the second row:
lattice minus series on $0.1<\kappa<0.2$.
(iv) Order-$\eps$ terms of the $\kappa^0$ coefficients: the
largest relative difference of the two computations. 
(v) At six pairs $(\kappa,\theta)$ with $\kappa=0.63$ to $1.13$, which carry $42\%$ of the Sinc error, the diagrams that dominate it were recomputed with the Sinc step refined by one level: the largest change of their sum at a tested point $(\kappa,\theta,c)$, in units of its estimate; $B_{60}$ changes by $+0.0003$.
$B_{60}$ changes by $+0.0003$. (vi) ``fit'': our fit~\cite{SM} of the all-order data of
Ref.~\cite{Yerokhin:2025kol}.}
\label{tab:checks}
\begin{tabular}{@{}l@{\hspace{4pt}}l@{\hspace{4pt}}l@{}}
\hline\hline
Check & This work & Reference\\
\hline
(i) largest pole of $S+C_H$ & $10^{-10}$ & $0$\\
\phantom{(i)} $B_{63}$ & $-\tfrac{8}{27}$ & same\\
\phantom{(i)} $B_{62}^{\rm SESE}$ & $-0.639669$ & same\\
\phantom{(i)} $B_{61}^{\rm SESE}(1S)$ & $48.388913$ & same\\
\phantom{(i)} $b_L(1S)$ & $-81.6437(3)$ & $-81.4(3)$~\cite{Pachucki:2003gt}\\
(ii) $A_{60}(1S)$, high energy & $-3.6641(3)$ & $-3.664240$~\cite{Pachucki:1993hi,Jentschura:2005xu}\\
(iii) $\Delta C_H$ & $+0.34\pm1.52$ & $0$\\
\phantom{(iii)} lattice $-$ series & $+0.42\pm1.87$ & $0$\\
(iv) $\ord(\eps)$ terms & $10^{-9}$ & $0$\\
(v) finer Sinc step & $0.25$ & $<1$\\
(vi) $2S-1S$, $B_{60}^{\rm SESE}$ & $14.1529(4)$ & $14.1(4)$~\cite{Jentschura:2005xu}\\
 & & $12.6(2.8)$, fit\\
\hline\hline
\end{tabular}
\end{table}

\emph{Results}---Table~\ref{tab:budget} lists the contributions. For the SESE set we obtain
$B_{60}^{\rm SESE}(1S)=-105.38(10)$; with the closed fermion loops (see below), the total is
\begin{equation}
B_{60}(1S)=-116.77(10).
\label{eq:result}
\end{equation}
The error comes almost entirely from the lattice integral $J_>$. For $2S$, the state dependence of all
sets~\cite{Jentschura:2005xu,Szafron:2019tho,SM} gives $B_{60}(2S)-B_{60}(1S)=15.2657(4)$ and
$B_{60}(2S)=-101.50(10)$, with an error common to both states.

\begin{figure}[t]
\includegraphics[width=\columnwidth]{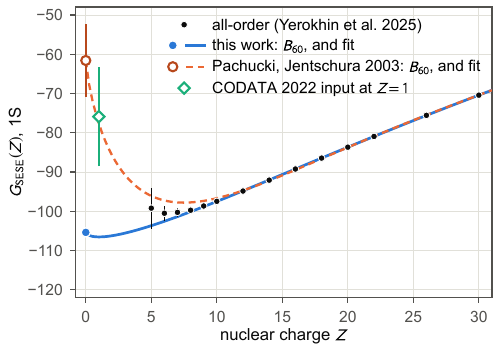}
\caption{The SESE remainder $G(Z)$ of the $1S$ state [Eq.~\eqref{eq:G}, $G(0)=B_{60}^{\rm SESE}$]: all-order
results of Ref.~\cite{Yerokhin:2025kol} (dots), our $B_{60}^{\rm SESE}$ and that of Ref.~\cite{Pachucki:2003gt}
at $Z=0$, and fits of the all-order data constrained by either. The $1\sigma$ uncertainty of the fit with our
$B_{60}^{\rm SESE}$ is at most 0.28 (near $Z=2.5$), narrower than its line. Diamond: the input of CODATA 2022 at $Z=1$~\cite{Yerokhin:2018gna,Mohr:2024kco}.}
\label{fig:gz}
\end{figure}

\emph{Comparison}---Table~\ref{tab:compare} compares our results with earlier ones. Our SESE value lies far
below that of Ref.~\cite{Pachucki:2003gt}, by $4.8$ times its estimated uncertainty. The
difference is essentially our hard part: our soft side differs from the part computed in
Ref.~\cite{Pachucki:2003gt}, $b_L+b_M$, by only $0.35$, mostly through $b_L$. Our value
agrees with the extrapolations of Refs.~\cite{Karshenboim:2019iuq} and~\cite{Yerokhin:2024cyw}, which use only all-order data. Figure~\ref{fig:gz} compares it with the all-order SESE results for
$1S$~\cite{Yerokhin:2025kol}. Our own fit of those data alone, with
natural-size priors on the unknown coefficients~\cite{SM}, is consistent with our value in most of its
variants and disfavors that of Ref.~\cite{Pachucki:2003gt}. Combining our $B_{60}^{\rm SESE}$ with the
data gives the SESE remainder at $Z=1$,
\begin{equation}
G(1)=-106.54(85),
\label{eq:G1}
\end{equation}
where the error includes the spread over $200$ fit variants; CODATA 2022 used
$-75.9(12.6)$~\cite{Mohr:2024kco,Yerokhin:2018gna}.

\begin{table}[t]
\caption{Our results and earlier ones. $\Delta/\sigma$: difference in units of the earlier uncertainty
(ours is negligible). (a) Our fit of the all-order $1S$ data of Ref.~\cite{Yerokhin:2025kol} alone; our value is within $2\sigma$ of it in $182$ of its $198$ variants~\cite{SM}. (b) From the fit of
Eq.~\eqref{eq:G1}; the error includes the spread over its variants~\cite{SM}. (c) CODATA's fit, redone with our
$B_{61}^{\rm SEVP}$. (d) SESE and free loops, as in CODATA.}
\label{tab:compare}
\begin{tabular}{@{}l@{\hspace{3pt}}r@{\hspace{5pt}}r@{\hspace{4pt}}r@{\hspace{4pt}}l@{}}
\hline\hline
 & This work & Earlier & $\Delta/\sigma$ & Ref.\\
\hline
$B_{60}^{\rm SESE}(1S)$ & $-105.38(10)$ & $-61.6(9.2)$ & $4.8$ & \cite{Pachucki:2003gt}\\
 & & $-90(12)$ & $1.3$ & \cite{Karshenboim:2019iuq}\\
 & & $-101.1(5.5)$ & $0.8$ & \cite{Yerokhin:2024cyw}\\
 & & $-100.0(2.7)$ & $2.0$ & (a)\\
$G(1)$ & $-106.54(85)$ & $-75.9(12.6)$ & & \cite{Yerokhin:2018gna}\\
$B_{71}^{\rm SESE}(1S)$ & $44(20)$ & & & (b)\\
$B_{60}^{\rm LbL}(1S)$ & $-2.713(32)$ & $-2.7(1.0)$ & & \cite{Sommerfeldt:2026}\\
 & & $0\pm2.6$ & & \cite{Karshenboim:2019iuq}\\
$B_{61}^{\rm SEVP}(1S)$ & $0.255868$ & $0.976394$ & & \cite{Pachucki:2001zz}\\
$B_{61}(1S)$ & $49.0684$ & $49.7889$ & & \cite{Mohr:2024kco}\\
$B_{60}(1S)$, (d) & $-114.25(10)$ & $-78.7(9.3)$ & $3.8$ & \cite{Mohr:2024kco}\\
 & & $-70.2(9.3)$ & $4.7$ & (c)\\
\hline\hline
\end{tabular}
\end{table}

\emph{Closed fermion loops}---We evaluate the other sets of Eq.~\eqref{eq:sets} in the same framework: SEVP
[Fig.~\ref{fig:diagrams}(c)], S(VP)E [Fig.~\ref{fig:diagrams}(d)], VPVP [Fig.~\ref{fig:diagrams}(e)], and LbL
[Fig.~\ref{fig:diagrams}(f)]~\cite{Czarnecki:2016lzl,Szafron:2019tho,Sommerfeldt:2026}; the Coulomb corrections to
the K\"all\'en--Sabry potential are taken from Refs.~\cite{Krachkov:2023oqc,Volkov:2025rmb}. Together they give
$-11.385(32)$. The LbL part agrees with the recent result of Ref.~\cite{Sommerfeldt:2026} and is
$31$ times more precise (Table~\ref{tab:compare}). Its error is that of its
lattice integral~\cite{SM}.

For the SEVP set we find $B_{61}^{\rm SEVP}(1S)=\tfrac{32}{45}(\ln2-\tfrac13)$, smaller than the value published in Ref.~\cite{Pachucki:2001zz} and used since 2001~\cite{Yerokhin:2008,Yerokhin:2018gna,Mohr:2024kco}
(Table~\ref{tab:compare}). The End Matter gives the derivation and three checks. Because CODATA's
closed-loop contributions to $B_{60}$ and $B_{71}$ were fitted to all-order remainders at $Z=1$ and
2~\cite{Mohr:2024kco}, the predicted energies of H, D and He$^+$ do not change; only the split among the coefficients changes. For the sets in CODATA's $B_{60}$ (SESE and free loops), our value is $3.8\sigma$ below CODATA's with the old $B_{61}^{\rm SEVP}$ and $4.7\sigma$ below with the corrected one (Table~\ref{tab:compare}).

\emph{Consequences for hydrogen}---A change $\Delta G$ of the remainder at $Z=1$ shifts the $nS$ levels by
$X\Delta G/n^3$, with $X=(\alpha/\pi)^2\alpha^6(m_r/m)^3mc^2/h$~\cite{Mohr:2024kco}. Replacing the SESE
remainder of CODATA 2022 by Eq.~\eqref{eq:G1} has the consequences listed in Table~\ref{tab:hydrogen};
relative to Ref.~\cite{Yerokhin:2024cyw}, $\Delta G=-2.4$ and all shifts are $13$ times
smaller~\cite{SM}. The
$1S$ level shifts by nearly the uncertainty of the $1S$ Lamb shift determined from the 2S--6P and 1S--2S
frequencies~\cite{Maisenbacher:2026nau}, as anticipated in that work from the result of Ref.~\cite{Yerokhin:2024cyw}. Because the
shift scales as $1/n^3$, it acts like a change of the proton radius, here by $3$ times the
uncertainty of the muonic-hydrogen value~\cite{Antognini:2013txn,Pachucki:2022tgl}; the radius from the
2S--$nS$ transitions moved in this way when the two-loop self-energy of Ref.~\cite{Yerokhin:2024cyw} replaced that of CODATA 2022~\cite{Bullis:2026ebw}. The 2S--6P frequency predicted with the Rydberg constant
from 1S--2S~\cite{Parthey:2011lfa} and the muonic radius changes by nearly the uncertainty of its measurement; prediction and measurement still agree~\cite{Maisenbacher:2026nau}. The uncertainty of $G(1)$ now contributes little to
this prediction, whose QED uncertainty is now limited by the radiative-recoil, nuclear-structure and
three-photon corrections~\cite{Maisenbacher:2026nau}, the last mainly from the estimate of
$C_{50}$~\cite{Karshenboim:2019iuq,Mohr:2024kco}. The LbL $B_{60}$, absent from CODATA
2022~\cite{Sommerfeldt:2026}, and the Coulomb corrections to the K\"all\'en--Sabry
potential~\cite{Krachkov:2023oqc}, published after its closing date, shift the levels further~\cite{SM}.

\begin{table}[t]
\caption{Consequences of Eq.~\eqref{eq:G1} for hydrogen, with $X=100.5$~Hz~\cite{Mohr:2024kco}.
Previous: Ref.~\cite{Maisenbacher:2026nau}; (a) for the whole two-photon part. (b) Adding the LbL $B_{60}$ and the
Coulomb corrections to the K\"all\'en--Sabry potential, not in CODATA 2022~\cite{SM}.}
\label{tab:hydrogen}
\begin{tabular}{@{}l@{\hspace{4pt}}r@{\hspace{6pt}}l@{}}
\hline\hline
  & Change & Previous\\
\hline
$\Delta G=G(1)-G_{\rm CODATA}(1)$ & $-30.6$ & \\
$1S$ level, $X\Delta G$ & $-3.08$~kHz & \\
\quad in units of $\sigma_{\rm exp}$ of $L(1S)$ & $0.86$ & \\
$r_p$ from H spectroscopy & $+0.0012$~fm & \\
\quad in units of $\sigma$ of $r_p(\mu{\rm H})$ & $3$ & \\
2S--6P frequency & $-0.41$~kHz & \\
\quad measured $-$ predicted & $+0.41(52)$~kHz & $0.00(53)$~kHz\\
\quad uncertainty from $G(1)$ & $11$~Hz & $126$~Hz (a)\\
(b) $1S$ level, in addition & $-0.25$~kHz & \\
(b) 2S--6P frequency, in total & $-0.45$~kHz & \\
\hline\hline
\end{tabular}
\end{table}

\emph{Conclusion}---We have evaluated the two-loop coefficient $B_{60}$ completely. The hard part, the last
unknown piece, is state independent and resolves the conflict between the perturbative and the all-order
results. The remaining uncertainty of $B_{60}(1S)$ comes mainly from the numerical integration on the
lattice. The uncertainty of $G(1)$, $\pm85$~Hz in the $1S$ level, comes mainly from the higher-order terms of
the fit. The method, a lattice in the momenta of the Coulomb photons combined with an expansion by regions
in $d$ dimensions, can be applied to excited states and to the two-loop binding corrections to the
bound-electron $g$ factor~\cite{Czarnecki:2017kva}.

\begin{acknowledgments}
  \emph{Acknowledgments}---We thank Zbigniew Duli\'nski for generous help in securing access to
  the Lem cluster in Wroc{\l}aw.  We thank Kirill Melnikov for sharing
  with us his private code SHELL3 which we used to analytically
  compute self-energy diagrams.  We thank Matthias Steinhauser for
  kindly sharing his experience with symbolic computation languages.
  We gratefully acknowledge Polish high-performance computing
  infrastructure PLGrid (Lem cluster at the WCSS centre in Wroc{\l}aw
  and Helios cluster at the Cyfronet center in Krak\'ow) for providing
  computer facilities and support within computational grants
  PLG/2026/020320, PLG/2026/020239, and PLG/2026/020306.  We also
  acknowledge a computing grant from Pozna\'nskie Centrum
  Superkomputerowo-Sieciowe (PCSS).  This research was supported by
  the Natural Sciences and Engineering Research Council of Canada
  (NSERC) and by the National Science Centre, Poland, under Grant
  No. 2019/34/E/ST4/00451, and was enabled in part by support provided
  by Calcul Qu\'ebec (calculquebec.ca) and the Digital Research
  Alliance of Canada (alliancecan.ca).

\end{acknowledgments}

\noindent\emph{Data availability}---The data that support the findings of this article (the amplitude
at the lattice points, the series coefficients and the soft-side constants) are not publicly available
at submission; they will be deposited in a public repository upon publication. The data are available
upon reasonable request from the authors.

\noindent\emph{Conflicts of interest}---The authors declare no conflicts of interest.

\noindent\emph{AI Use Disclosure}---Under the authors' direction, AI
agents (Claude Opus~5.5 and Fable~5.2 in Anthropic's Claude Code)
developed parts of the software used to evaluate $B_{60}$ and managed
the large-scale calculations. The agents also carried out
complementary calculations and cross-checks, and contributed to
writing the text and the supplement. The authors analyzed the
discrepancies with earlier work and take full responsibility for the
scientific content and conclusions of this work.

\clearpage
\onecolumngrid
\begin{center}\textbf{End Matter}\end{center}
\twocolumngrid
\setcounter{equation}{0}
\renewcommand{\theequation}{A\arabic{equation}}

\emph{Appendix A: The SEVP coefficient $B_{61}^{\rm SEVP}$}---In the notation of Ref.~\cite{Pachucki:2001zz}, the
logarithmic SEVP contribution to the $1S$ level is the sum of its Eqs.~(44) and (46), with $\mathcal{E}$ the common
factor, $\epsilon$ the photon-energy cutoff and $L=\ln\alpha^{-2}$:
\begin{align}
C_L&=\mathcal{E}\left(-\tfrac{4}{15}\right)\left[-\tfrac23\ln^2\tfrac{\epsilon}{\alpha^2}
+2(1-2\ln2)\ln\tfrac{\epsilon}{\alpha^2}+N\right],\\
C_M&\to2\,\mathcal{E}\left(\tfrac{10}{9}-\tfrac43\ln(2\epsilon)\right)\left(-\tfrac{4}{15}\right)\ln\alpha .
\end{align}
With $\ln(\epsilon/\alpha^2)=\ln\epsilon+L$, the terms $L\ln\epsilon$ cancel, and
\begin{equation}
C_L+C_M=\mathcal{E}\,\tfrac{4}{15}\left[\tfrac23L^2+\tfrac83\left(\ln2-\tfrac13\right)L\right]+\dots,
\end{equation}
i.e., $B_{62}^{\rm SEVP}=\tfrac{8}{45}$ and $B_{61}^{\rm SEVP}(1S)=\tfrac{32}{45}(\ln2-\tfrac13)=0.255868$.
Equation~(47) of Ref.~\cite{Pachucki:2001zz} has $4(\tfrac29+\ln2)$ in place of $\tfrac83(\ln2-\tfrac13)$,
i.e., $B_{61}^{\rm SEVP}(1S)=\tfrac{32}{135}+\tfrac{16}{15}\ln2=0.976394$; the difference is
$\tfrac{4}{15}(\tfrac{16}{9}+\tfrac43\ln2)=0.720526$. This coefficient depends on the state; the
difference $B_{61}^{\rm SEVP}(nS)-B_{61}^{\rm SEVP}(1S)$ [Eq.~(6.3) of Ref.~\cite{Jentschura:2005xu}] is not
affected, so the correction is the same for all $nS$ states. We confirm the corrected value in
three ways. (a) Our $d$-dimensional soft side for SEVP gives $0.255868$. It uses the same matrix elements as SESE, where they reproduce the known $B_{62}^{\rm SESE}$ and $B_{61}^{\rm SESE}$. (b) The poles of the SEVP hard part come from the small-$\kappa$ expansion of the
one-loop three-Coulomb amplitude with a vacuum-polarization loop in a Coulomb photon, integrated in $d$
dimensions independently of the soft side. They cancel those of the soft side; with the middle-region matrix element of (a), the published value would require a different $\eps^{-1}$ pole. (c) The all-order SEVP results of Ref.~\cite{Yerokhin:2008} for $1S$, at $10$ values of
$Z\le30$, agree with it. We subtract the known terms with $B_{50}$, $B_{62}$ and $B_{72}=-\tfrac{5}{72}\pi$~\cite{Yerokhin:2018gna} ($x=\Za$, $L=\ln x^{-2}$, all coefficients of the SEVP set) and fit $B_{61}L+B_{60}+x(B_{71}L+B_{70})$ for $Z\le15$, adding $B_{80}x^2$ for $Z\le20,\ 25\ \mathrm{and}\ 30$. The four
fits give $B_{61}=0.14(29)$ to $0.33(11)$, $3\sigma$ to
$6\sigma$ from the published value. This significance depends on the model of the higher orders: with one more term ($x^2$ for $Z\le15$, $x^2L$ for the wider windows) the fits still agree
with our value, but the published one is then within $2.3\sigma$~\cite{SM}. With our $B_{61}$
fixed, the four fits give $B_{60}=-6.380(56)$ to $-6.28(14)$, in agreement with
our direct result, $-6.3166(1)$; with both fixed, $x(B_{71}L+B_{70})$ alone describes all $10$ points, with
$\chi^2=2.7$ for $8$ degrees of freedom.

The total $B_{61}(1S)$ used by CODATA 2022~\cite{Mohr:2024kco}, $49.7889$, becomes
$49.0684$. The all-order SEVP remainders extracted with the old value~\cite{Yerokhin:2008,Yerokhin:2018gna}
change by $+0.720526L=+7.09$ at $Z=1$, so that $B_{61}L$ plus the remainder, and with it
the energy, is unchanged at $Z=1$ and 2. CODATA's two-point fit of the closed-loop contributions to $B_{60}$ and
$B_{71}$~\cite{Mohr:2024kco}, repeated with the corrected $B_{61}$, moves $B_{60}(1S)$ by $+8.48$ to $-70.2(9.3)$ and $B_{71}(1S)$
by $-19.4$. The closed-loop part of CODATA's $B_{60}$, $-17.1$, becomes
$-8.6$, close to our direct result, $-8.86748(11)$, for the same diagrams.

\end{document}